# AI-Powered Prevention and Early Intervention for Stress, Depression, and Anxiety: A Randomized Clinical Trial

Julie Y. A. Cachia
Xuan Zhao
Wenxi Pu
Chi Liao
Merel Keijsers
Julian De Freitas
Rebecca Fortgang

Harvard Business School

# AI-Powered Prevention and Early Intervention for Stress, Depression, and Anxiety: A Randomized Clinical Trial

Julie Y. A. Cachia
Flourish Science

Xuan Zhao
Stanford University

Wenxi Pu
University of Manitoba

Chi Liao
University of Manitoba

Merel Keijsers
University of Manitoba

Julian De Freitas
Harvard Business School

Rebecca Fortgang
Harvard Medical School

Funding for this research was provided in part by Harvard Business School.

# AI-Powered Prevention and Early Intervention for Stress, Depression, and Anxiety: A Randomized Clinical Trial

Julie Y. A. Cachia, PhD[1]; Xuan Zhao, PhD[1,2]; Wenxi Pu, PhD[3]; Chi Liao, PhD[3]; Merel Keijsers, PhD[4]; Julian De Freitas, PhD[5]; Rebecca G. Fortgang, PhD[6,7]

[1] Flourish Science, Palo Alto, CA, USA

[2] Stanford University, Department of Psychology, Stanford, CA, USA

[3] Asper School of Business, University of Manitoba, Winnipeg, MB, Canada

[4] Department of Psychology, University of Manitoba, Winnipeg, MB, Canada

[5] Harvard University, Harvard Business School, Boston, MA, USA

[6] Center for Precision Psychiatry, Massachusetts General Hospital, Boston, MA, USA

[7] Harvard Medical School, Boston, MA, USA

Corresponding authors:

Rebecca G. Fortgang (rfortgang@mgh.harvard.edu); Julie Y. A. Cachia (julie@myflourish.ai).

# Abstract

Randomized evidence for purpose-built generative AI mental health support remains limited. In this preregistered trial, 1,137 unscreened university students were assigned to 6 weeks of a generative AI-powered mobile intervention (“Flourish”) or care as usual. Across the full sample, Flourish produced more favorable trajectories for perceived stress ($\beta = -0.03$, $p = 0.010$), depressive symptoms ($\beta = -0.03$, $p = 0.006$), and anxiety symptoms ($\beta = -0.04$, $p = 0.001$). Among participants with lower baseline symptoms, Flourish buffered deterioration; among those with elevated symptoms, improvements were larger with Flourish for depression ($d = 1.03$ vs 0.56) and anxiety ($d = 0.91$ vs 0.60), with meaningful improvement in 52.3% vs 31.7% and 50.6% vs 38.1%, respectively. Reduced perceived stress emerged as a potential pathway to symptom improvement. To our knowledge, this is the first trial supporting purpose-built, safety-first generative AI for mental health prevention and early intervention in an unscreened population.

# Introduction

Mental health care is among the largest unmet needs in global health. Depressive and anxiety disorders accounted for more than 90 million disability-adjusted life-years in 2021,[1] and mental disorders are the leading cause of years lived with disability among young people.[2,3] A 2025 survey of 135 higher education institutions found that 37% of students screened positive for depression and 32% for anxiety, yet only 60% of symptomatic students received any professional support.[4] This gap extends beyond those who meet symptom thresholds, as many people experience elevated stress,[5] which predicts the onset and worsening of depressive and anxiety symptoms.[6] Perceived stress may therefore represent a proximal, shared pathway to depression, anxiety, and other internalizing psychopathology, making it a broad and early target for intervention.

Reaching people upstream, however, requires support beyond traditional care. Common barriers—time, cost, and a preference to self-manage—limit the accessibility and acceptability of traditional care at the population level.[7,8] Closing this gap requires accessible, scalable first-line support for stress and emerging mental health symptoms that can reach people, including those who may never seek formal care, before distress escalates to crisis.[9,10]

Young people are already turning to AI for this support. Therapy and companionship are among the most common uses of generative AI,[11] and nearly 1 in 5 US adolescents and young adults report using AI chatbots for mental health advice, often without disclosing this use to others.[12,13] Yet much of this use occurs through general-purpose assistants and companion apps that were not designed for mental health support.[14,15] These tools can miss suicide risk,[16,17] respond inappropriately,[18,19] reinforce maladaptive cognition[20], or prioritize engagement in ways that are misaligned with user well-being.[21–24] These risks may be particularly consequential for young people, who may be less able to evaluate the reliability of AI-generated advice.[25,26]

One prominent model for AI in mental health is an “AI therapist” that emulates a human clinician and delivers treatment.[27,28] This model promises to scale care without scaling the workforce, but it places AI in a high-stakes clinical role with limited evidence and serious consequences for failure. In the current study, we tested a different model: AI as a purpose-built, first-line coach that supports emotional awareness, psychoeducation, and structured skill practice. In this model, AI does not diagnose or replace therapy; it recommends, personalizes, and guides evidence-based support to reach people early and help bridge gaps in existing care, while clinicians provide oversight and quality assurance.[9,10]

Digital interventions continue to represent a primary pathway for increasing access to mental health support. Purpose-built, self-guided interventions are often grounded in evidence-based approaches, can reduce symptoms at scale,[29–31] and are well established as first-line options within stepped care.[32] However, many struggle to sustain engagement, in part because rigid, predetermined programs cannot readily adapt to users’ changing needs.[33] Purpose-built AI can combine the empirical grounding and structure of these interventions with the flexibility, personalization, and conversational engagement of generative AI, dynamically matching evidence-based techniques to individuals’ needs in real time[34–37] while providing guidance, encouragement, and accountability to support engagement and adherence.[38] Realizing these benefits safely requires clinically informed architecture, dedicated safety infrastructure, and mechanisms for human oversight.[8,28,39,40]

The Flourish app instantiates this framework through a conversational AI coach (“Sunnie”) built on a multi-agent architecture that coordinates input routing, risk detection, evidence-based response generation, structured tools, and clinician review (Fig. 1), together with a closed-loop behavior change design that connects conversational support to skill practice, habit formation, weekly reflection, and goal setting (Supplementary Fig. 1). An earlier version improved several well-being outcomes but did not significantly reduce distress-related outcomes, including perceived stress, depressive symptoms, or anxiety symptoms.[41] The platform has since been expanded to target these outcomes more directly through enhanced psychoeducation, conversational support, and structured skill practice (see intervention and safety details in Supplementary Methods 1).

**Fig. 1:** Architecture of the agentic AI system underlying the “Chat with Sunnie” feature in the Flourish platform.

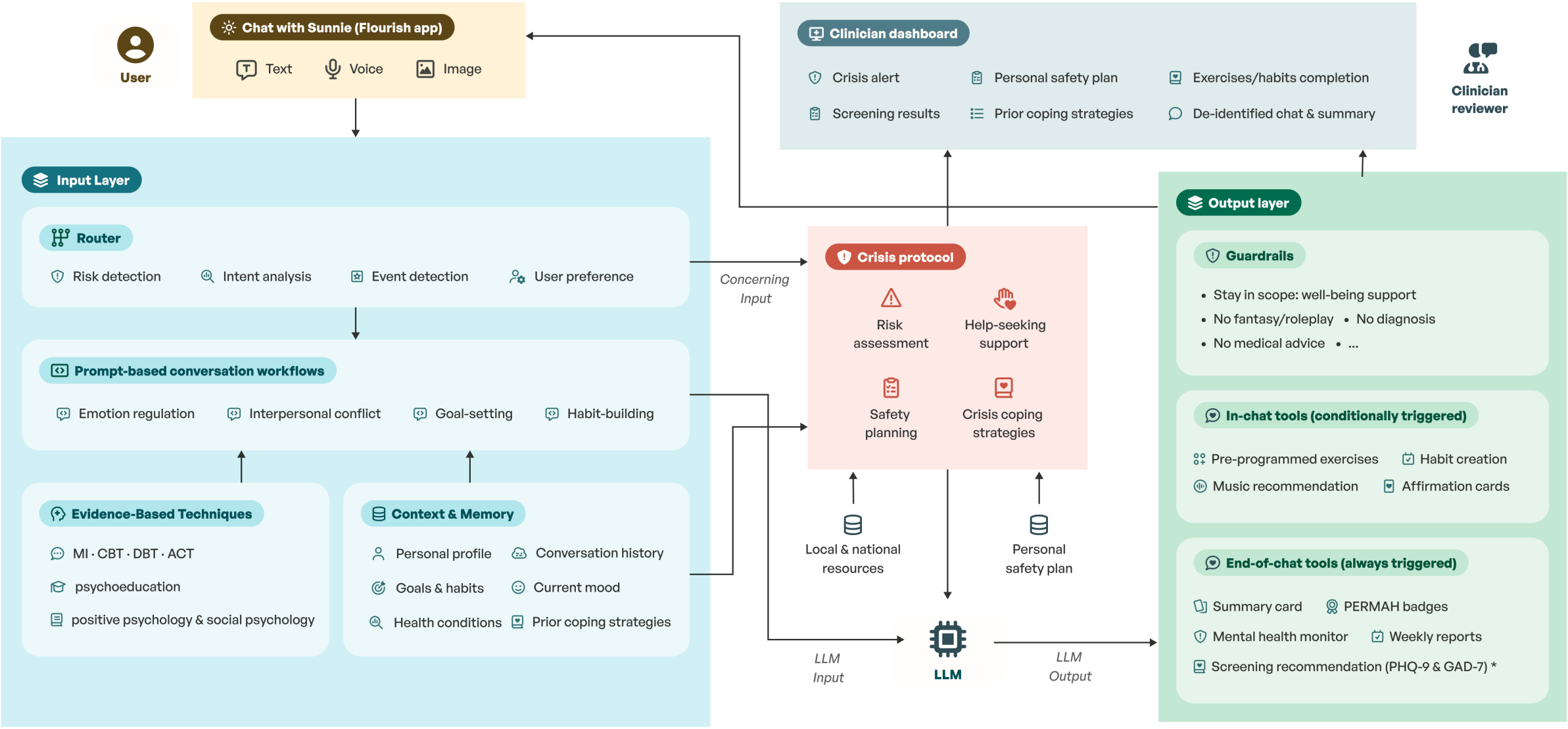

*Note*. The system architecture behind the “Chat with Sunnie” feature in the Flourish app is organized into four color-coded zones: input (blue), safety (red), output (green), and clinician review (gray). When a user submits a message through the multimodal chat interface, the input is first processed by a router that performs risk detection, intent analysis, event detection, and user preference handling. If a concerning input is detected, the message is routed to the crisis protocol, which retrieves the user’s personal profile, short-term and long-term memory, saved safety plan if available, and relevant local or national crisis resources. This information is incorporated into the large language model (LLM) prompt to generate a safety-specific response. If no concerning input is detected, the message is routed to one of several prompt-based conversation workflows grounded in evidence-based techniques, such as motivational interviewing (MI), cognitive behavioral therapy (CBT), dialectical behavior therapy (DBT), acceptance and commitment therapy (ACT), positive psychology, and social psychology. These workflows assemble relevant user and conversation context, draw on personalized memory, and send the assembled prompt to a frontier model (GPT-4o and GPT-4.1 at the time of the study) to generate the output. The output layer then processes the response under explicit guardrails and conditionally calls in-chat tools, presented within the chat, and end-of-chat tools, presented after the chat, as appropriate. The clinician dashboard presents de-identified session- and user-level data in real time, enabling evaluation of clinical safety, adherence to best practices, and continued iteration on system design. A real-time alert can be sent to a designated clinician when a situation is classified as an emergency. Solid arrows denote primary data flow. PHQ-9 and GAD-7 in-app screening surveys were not available during the study.

Here we report a preregistered randomized clinical trial testing whether Flourish reduces perceived stress, depressive symptoms, and anxiety symptoms over 6 weeks in a general college-student sample recruited without symptom screening. This population is particularly relevant to prevention and early intervention given its high burden of mental health symptoms, elevated stress, and unmet need for support.[4,5] To examine whether effects varied by baseline severity, we tested for early-intervention effects among participants with elevated symptoms and for preventive effects, via reduced deterioration, among those with low baseline severity. In post hoc analyses, we examined perceived stress as a potential pathway, testing whether treatment-related differences in perceived stress predicted subsequent differences in depressive and anxiety symptoms.

# Methods

## Trial Registration and Preregistration

The trial was prospectively registered on ClinicalTrials.gov on October 29, 2024 (NCT06668532), and approved by the university Research Ethics Board (REB; HE2025-0023). All participants provided informed consent prior to participation. The primary analysis plan was preregistered separately on AsPredicted (No. 195,084; https://aspredicted.org/yrw2-szwp.pdf), specifying longitudinal linear mixed-effects models with participant and institution as random effects and the condition × time interaction as the primary test. As data were collected at a single institution across 2 academic terms, academic term replaced the preregistered institution-level random effect as the clustering variable. Baseline symptom severity analyses followed the preregistered exploratory plan. No patients or members of the public were involved in the design, conduct, or reporting of this trial. Potential adverse events were ascertained through spontaneous reports to study investigators and review of open-ended survey responses (see Supplementary Methods 2 for detailed procedures).

## Participants

A total of 1137 undergraduate students were recruited through a large North American university’s Sona research participation system during the summer and fall 2025 academic terms in exchange for research credit. Participants were required to be at least 18 years old; no other eligibility criteria were applied. Sample size was determined by available enrollment in the university research participation system.

## Randomization and masking

Participants were randomized in a 1:1 ratio through Qualtrics’ built-in randomizer at the end of the baseline survey to either the treatment condition or a care-as-usual control condition in a parallel-group superiority design. Simple randomization was used with no stratification or blocking. The allocation sequence was computer-generated and implemented automatically by the survey platform; research personnel did not have access to the allocation sequence or to individual condition assignments at any point during the study. Participants assigned to treatment received access to the Flourish app and were instructed to use it at least twice weekly for 6 weeks; however, research credit was awarded based on survey completion, independent of app engagement. Participants assigned to the control condition did not receive access to Flourish during the study period and retained access to usual campus or personal mental health resources. Outcomes were assessed via online surveys at baseline and biweekly across the 6-week study period. Because access to the app revealed condition assignment, participants could not be masked to treatment allocation.

## Intervention: The Flourish Platform

Participants assigned to the intervention received access to Flourish, a self-guided digital mental health app available on iOS and Android. The platform builds on the proactive behavior loop evaluated previously,[41] which connected three components: real-time conversational support from Sunnie, an AI well-being coach; brief, interactive evidence-based activities; and daily and weekly insights that summarized patterns in mood and well-being and fed back into subsequent support. The activity library included established techniques spanning positive psychology, emotion regulation, social connection, and stress management, such as Three Good Things,[42] compliment giving,[43,44] and paced breathing.[45] Sunnie supported emotional awareness and recommended context-sensitive activities based on users’ conversations. Together, these components formed a personalized feedback loop from awareness to action, reflection, and renewed engagement.

The version evaluated in the present trial substantially extended this foundation to address psychological distress more directly. Intervention content was expanded with additional evidence-based activities targeting stress and emotion regulation, including progressive muscle relaxation[46] and guided imagery,[47] alongside broader integration of principles from cognitive behavioral therapy, dialectical behavior therapy, acceptance and commitment therapy, motivational interviewing, and mindfulness-based stress reduction. Conversational and safety workflows were also refined through iterative testing. These changes broadened the predominantly preventive, strengths-based focus of the earlier intervention.

The enhanced platform also integrated support more tightly across components and over time. Sunnie’s longitudinal memory and tool-calling capabilities were substantially expanded, allowing a richer representation of each user’s history (including goals, habits, previously used coping strategies and their effectiveness) to inform subsequent conversations and personalized activity recommendations, and enabling Sunnie to select, initiate, and guide structured activities in the moment within conversations. New longitudinal behavior-change features extended support beyond individual sessions: a habit builder enabled users to translate helpful coping strategies and personally meaningful goals into recurring practices and track them over time, while the Memory Jar enabled users to capture and revisit meaningful experiences and reflections. The platform also included an enhanced, AI-moderated peer community where users could share reflections and experiences from practicing well-being activities and engage with others’ contributions.

Flourish operated under a clinician-developed safety protocol that included automated risk detection, structured safety workflows, AI-guided safety planning, and clinician review of de-identified conversations flagged for potential safety concerns. See Fig. 1 and Supplementary Methods 1 for additional details on the technical architecture, intervention components, and safety-monitoring workflow.

## Outcomes

The primary outcomes were perceived stress, depressive symptoms, and anxiety symptoms, assessed at baseline and at Weeks 2, 4, and 6. All three outcomes were preregistered primary outcomes.

**Perceived stress.** Perceived stress was assessed using the 4-item Perceived Stress Scale (PSS-4),[48,49] adapted to refer to the preceding 2 weeks. The items assess perceived unpredictability, lack of control, and overwhelm (e.g., “How often have you felt that difficulties were piling up so high that you could not overcome them?”). Items were rated from 0 (never) to 4 (very often); the 2 positively worded items were reverse-scored and all 4 items summed, yielding scores from 0 to 16, with higher scores indicating greater perceived stress. Internal consistency across waves ranged from $\alpha = .69$ to .74.

**Depressive symptoms.** Depressive symptoms were assessed using the 2-item Patient Health Questionnaire (PHQ-2),[50] which assesses depressed mood and anhedonia over the preceding 2 weeks (e.g., “Little interest or pleasure in doing things”). Items were rated from 0 (not at all) to 3 (nearly every day) and summed, yielding scores from 0 to 6, with higher scores indicating greater depressive symptom severity. Internal consistency across waves ranged from $\alpha = .66$ to .75.

**Anxiety symptoms.** Anxiety symptoms were assessed using the 2-item Generalized Anxiety Disorder scale (GAD-2),[51] which assesses anxiety and uncontrollable worry over the preceding 2 weeks (e.g., “Feeling nervous, anxious or on edge”). Items were rated from 0 (not at all) to 3 (nearly every day) and summed, yielding scores from 0 to 6, with higher scores indicating greater anxiety symptom severity. Internal consistency across waves ranged from $\alpha = .81$ to .86.

## Statistical Analyses

Primary analyses used linear mixed-effects models in R, fit using the lme4[52] and lmerTest[53] packages to estimate trajectories for stress, as well as depression and anxiety symptoms over time. Standardized coefficients and effect sizes were computed using the parameters[54] and effectsize[55] packages, respectively. For each outcome, models included fixed effects of condition, time, and the condition × time interaction, with random intercepts for participant and academic term. Time was zero-centered, with the 4 assessment waves (baseline, Week 2, Week 4, and Week 6) coded as -1.5, -0.5, 0.5, and 1.5, respectively. The condition × time interaction served as the primary test of intervention effects. All randomized participants were analyzed under an intention-to-treat approach to preserve the benefits of randomization. Mixed-effects models included all available outcome data under a missing-at-random assumption (see Supplementary Note 3 for attrition and missingness checks). Although the preregistered exclusion criteria were not applied in primary analyses to retain the full randomized sample, sensitivity analyses showed that results were robust when these criteria were applied (see Supplementary Note 1). Post hoc sensitivity analyses additionally adjusted for baseline socioeconomic status as a five-category variable, with academic term treated as a fixed effect and a participant-level random intercept (Supplementary Note 2). All statistical tests were two-sided where applicable, with significance evaluated at $\alpha = .05$. Unless otherwise noted, $p$ values were not adjusted for multiple comparisons; Bonferroni corrections were applied to exploratory demographic moderation and engagement analyses (Supplementary Note 5).

To examine whether intervention effects varied across baseline severity, we tested whether benefits were concentrated among participants with elevated symptoms, consistent with an early intervention effect, or also extended to participants with low baseline severity through reduced deterioration relative to control, consistent with a broader preventive effect. We categorized participants separately for each outcome. Depressive and anxiety symptoms were classified as low ($<3$) or elevated ($\geq 3$) using established PHQ-2 and GAD-2 screening thresholds.[56] For perceived stress, for which no validated cutoff exists, we used the scale midpoint to classify participants as having lower (PSS-4 $<8$) or higher (PSS-4 $\geq 8$) baseline stress. We then fit full interaction models of condition, time, and baseline-severity group, with the condition × time × baseline-severity interaction serving as the formal test of moderation. To aid interpretation, we also examined trajectories within baseline-severity strata for each outcome.

Among participants with observed scores at both baseline and Week 6, we calculated within-condition standardized mean changes separately by condition and baseline-severity group. The mean baseline-to-Week 6 change was standardized using the square root of the average of the baseline and Week 6 variances. Effect sizes were oriented so that positive values indicated improvement and negative values indicated worsening.

Meaningful-change analyses were limited to depressive and anxiety symptoms and to participants with elevated baseline PHQ-2 or GAD-2 scores and observed Week 6 outcome data. Because these are brief screening measures with 0–6 score ranges, meaningful change was defined as a reduction of at least 2 points from baseline to Week 6. Under linear rescaling, this corresponds to approximately a 9-point reduction on the PHQ-9 and a 7-point reduction on the GAD-7, exceeding established minimally important differences (MIDs) of 5 points for the PHQ-9[57] and 4 points for the GAD-7[58] and thus representing a conservative proxy for clinically meaningful change on the full-length scales. These analyses used chi-square tests, risk ratios, absolute risk reduction, and number needed to treat (NNT = 1/ARR).

To examine perceived stress as a potential pathway linking the intervention to subsequent changes in depressive and anxiety symptoms, we conducted a post hoc random-intercept cross-lagged panel model (RI-CLPM)[59] using the lavaan package[60] in R. The model jointly included perceived stress, depressive symptoms, and anxiety symptoms at baseline and Weeks 2, 4, and 6. Repeated measures of each outcome were decomposed into a stable between-person random intercept and wave-specific within-person components, allowing stable between-person differences and their covariation to be separated from within-person deviations over time. Random intercepts were allowed to covary. At the within-person level, adjacent-wave autoregressive and reciprocal cross-lagged paths were estimated simultaneously, along with within-wave residual covariances to account for occasion-specific shared variance, including related item content across measures. Corresponding autoregressive and cross-lagged paths were initially freely estimated across intervals and subsequently constrained to equality; the stationary model was retained if these constraints did not worsen model fit. Treatment condition predicted the within-person components at each postbaseline wave, with these paths freely estimated across waves, and academic term was included as a covariate predicting within-person components at all waves. The model was estimated using robust maximum likelihood (MLR), with full-information maximum likelihood for missing data. Overall model fit was evaluated using the robust comparative fit index (CFI), Tucker-Lewis index (TLI), root mean square error of approximation (RMSEA), and standardized root mean square residual (SRMR). Nested models were compared using a robust scaled $\chi^2$ difference test. The focal indirect effects tested the temporal sequence from treatment through Week 4 perceived stress to Week 6 depressive and anxiety symptoms. For inference on the focal indirect effects, the stationary model was re-estimated using maximum likelihood (ML) with 5,000 nonparametric bootstrap resamples and percentile 95% confidence intervals; point estimates were identical to those from the corresponding MLR fit. Earlier Week 2 and serial stress pathways, as well as reciprocal symptom-to-stress pathways, were also examined. Two sensitivity analyses assessed robustness to alternative longitudinal specifications: an RI-CLPM allowing treatment to predict the random intercepts and a conventional cross-lagged panel model using observed scores. Technical specifications and full estimates are reported in Supplementary Note 7.

## Results

### Participant Characteristics

A total of 1,137 participants were enrolled in the study between May and November 2025 and randomized to either the treatment condition ($n = 556$) or care-as-usual ($n = 581$). Baseline characteristics were comparable across conditions (all $p > .05$; Table 1), except for subjective socioeconomic status (SES), which differed when analyzed categorically ($\chi^2(4) = 23.74$, $p < .001$), but not as an ordinal score (Mann–Whitney $p = .10$). Adjusting for SES did not materially change the primary treatment effects (all $p \leq .010$; Supplementary Note 2). Overall, 74.6% completed all 4 surveys; completion rates were nearly identical between conditions, with no differential attrition (Fig. 2; Supplementary Note 3). During the study period, no adverse events attributable to the intervention were reported to the study investigators or Research Ethics Board, and none were identified through review of open-ended responses collected across survey waves.

**Table 1** Participant characteristics

| Characteristic | Control ($n = 581$) | Treatment ($n = 556$) | Total ($N = 1,137$) |
|---|---|---|---|
| Age, mean (SD), y | 20.63 (5.11) | 20.91 (5.58) | 20.77 (5.34) |
| Sex | | | |
| Female | 434 (74.7) | 419 (75.4) | 853 (75.0) |
| Male | 147 (25.3) | 136 (24.5) | 283 (24.9) |
| Missing | 0 (0) | 1 (0.2) | 1 (0.1) |
| Race/Ethnicity, No. (%) | | | |
| American Indian/Indigenous | 5 (0.9) | 11 (2.0) | 16 (1.4) |
| Asian | 133 (22.9) | 145 (26.1) | 278 (24.5) |
| Black or African American | 74 (12.7) | 65 (11.7) | 139 (12.2) |
| Hispanic | 8 (1.4) | 4 (0.7) | 12 (1.1) |
| Middle Eastern | 20 (3.4) | 19 (3.4) | 39 (3.4) |
| Pacific Islander | 5 (0.9) | 1 (0.2) | 6 (0.5) |

| Characteristic | Control<br>($n$ = 581) | Treatment<br>($n$ = 556) | Total<br>($N$ = 1,137) |
| --- | --- | --- | --- |
| White | 222 (38.2) | 213 (38.3) | 435 (38.3) |
| Multiracial | 50 (8.6) | 52 (9.4) | 102 (9.0) |
| Other/Self-identified | 64 (11.0) | 45 (8.1) | 109 (9.6) |
| Missing | 0 (0) | 1 (0.2) | 1 (0.1) |
| International student, % | 51 (8.8) | 62 (11.2) | 113 (9.9) |
| Subjective socioeconomic status | | | |
| Always stressful (1) | 63 (10.8) | 29 (5.2) | 92 (8.1) |
| Often stressful (2) | 86 (14.8) | 117 (21.0) | 203 (17.9) |
| Sometimes stressful (3) | 234 (40.3) | 186 (33.5) | 420 (36.9) |
| Rarely stressful (4) | 131 (22.5) | 150 (27.0) | 281 (24.7) |
| Never stressful (5) | 67 (11.5) | 73 (13.1) | 140 (12.3) |
| Missing | 0 (0) | 1 (0.2) | 1 (0.1) |
| Baseline severity scores | | | |
| PSS-4 perceived stress, mean (SD) | 7.21 (2.93) | 7.00 (2.94) | 7.10 (2.94) |
| PHQ-2 depression, mean (SD) | 1.71 (1.48) | 1.63 (1.47) | 1.67 (1.47) |
| GAD-2 anxiety, mean (SD) | 2.55 (1.83) | 2.54 (1.83) | 2.55 (1.83) |
| Baseline severity group | | | |
| Stress, Low (PSS-4 < 8) | 324 (55.8) | 312 (56.1) | 636 (55.9) |
| Stress, Elevated (PSS-4 ≥ 8) | 257 (44.2) | 244 (43.9) | 501 (44.1) |
| Depression Low (PHQ-2 < 3) | 428 (73.7) | 433 (77.9) | 861 (75.7) |
| Depression Elevated (PHQ-2 ≥ 3) | 153 (26.3) | 123 (22.1) | 276 (24.3) |
| Anxiety Low (GAD-2 < 3) | 342 (58.9) | 312 (56.1) | 654 (57.5) |
| Anxiety Elevated (GAD-2 ≥ 3) | 239 (41.1) | 244 (43.9) | 483 (42.5) |

*Note.* PSS-4: 4-item Perceived Stress Scale (range, 0–16); PHQ-2: Patient Health Questionnaire items 1–2 (depression subscale, range 0–6); GAD-2: Generalized Anxiety Disorder items 3–4 (anxiety subscale, range 0–6)

**Fig. 2:** CONSORT flow diagram.

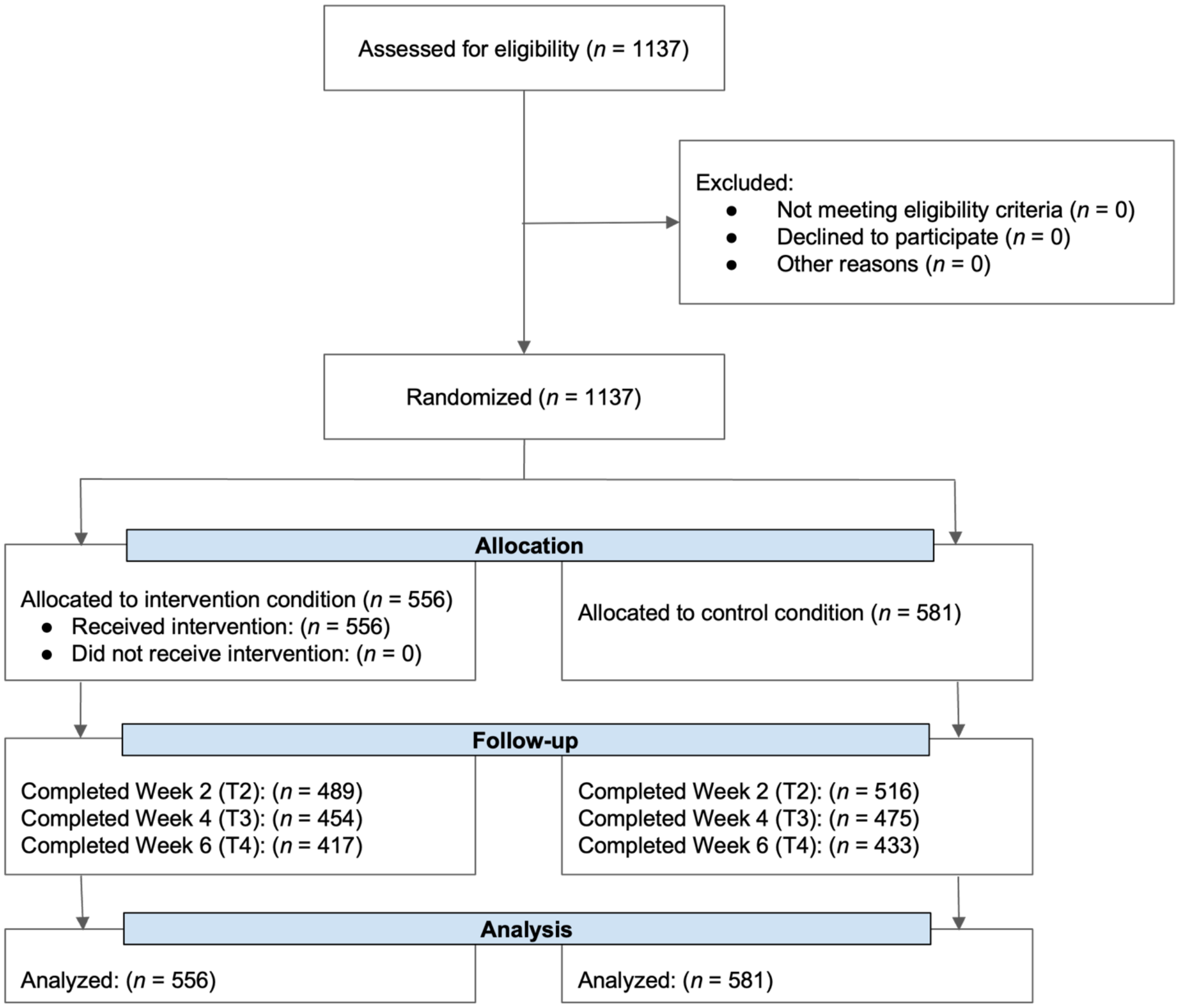

*Note.* Students self-selected into the study through the university’s SONA research participation system before eligibility assessment.

By Week 6, participants assigned to treatment had transcribed an average of 18.9 app-tracked active days ($SD = 10.2$), exceeding the instructed minimum of twice weekly (12 days total). Engagement patterns and exploratory moderation and dose-response analyses are reported in Supplementary Notes 4 and 5.

## Primary Outcomes

Descriptive statistics and full model estimates for all analyses are shown in Supplementary Note 6.

**Perceived Stress Trajectories.** The condition × time interaction for perceived stress was significant ($\beta = -0.03$; 95% CI [-0.05, -0.01]; $p = .010$): perceived stress increased over time in the control condition ($\beta = 0.08$; 95% CI [0.05, 0.11]; $p < .001$) but did not change significantly in the treatment condition ($\beta = 0.02$; 95% CI [-0.02, 0.05]; $p = .306$). Between-condition differences were not significant at baseline or Week 2, emerged at Week 4 ($p = .004$), and remained significant at Week 6, when perceived stress was lower in the treatment condition than in control ($d = 0.22$; 95% CI [0.09, 0.36]; $p = .001$).

**Depressive Symptom Trajectories.** The condition × time interaction for depressive symptoms was significant ($\beta = -0.03$; 95% CI [-0.05, -0.01]; $p = .006$): depressive symptoms increased over time in the control condition ($\beta = 0.09$; 95% CI [0.06, 0.12]; $p < .001$) but not in the treatment condition ($\beta = 0.03$; 95% CI [-0.01, 0.06]; $p = .10$). Between-condition differences were not significant at baseline, Week 2, or Week 4, but by Week 6, depressive symptoms were significantly lower in the treatment condition than in the control condition ($d = 0.21$; 95% CI [0.08, 0.35]; $p = .002$).

**Anxiety Symptom Trajectories.** The condition × time interaction for anxiety symptoms was significant ($\beta = -0.04$; 95% CI [-0.06, -0.01]; $p = .001$): anxiety symptoms decreased over time in the treatment condition ($\beta = -0.04$; 95% CI [-0.07, -0.01]; $p = .009$) but not in the control condition ($\beta = 0.03$; 95% CI [0.00, 0.06]; $p = .052$). Between-condition differences were not significant at baseline, Week 2, or Week 4, but by Week 6, anxiety symptoms were significantly lower in the treatment condition than in the control condition ($d = 0.18$; 95% CI [0.04, 0.31]; $p = .009$).

## Intervention Effects Across Baseline Severity

The condition × time × baseline-severity interactions were not statistically significant for perceived stress ($b = 0.01$, $SE = 0.06$, $t = 0.14$, $p = .891$), depressive symptoms ($b = -0.03$, $SE = 0.04$, $t = -0.91$, $p = .363$), or anxiety symptoms ($b = -0.01$, $SE = 0.03$, $t = -0.25$, $p = .799$). Subgroup-specific estimates are therefore presented descriptively to characterize trajectories within the outcome-specific baseline groups (Fig. 3 and Table 2).

**Fig. 3:** Trajectories of perceived stress, depressive symptoms, and anxiety symptoms by condition and baseline severity.

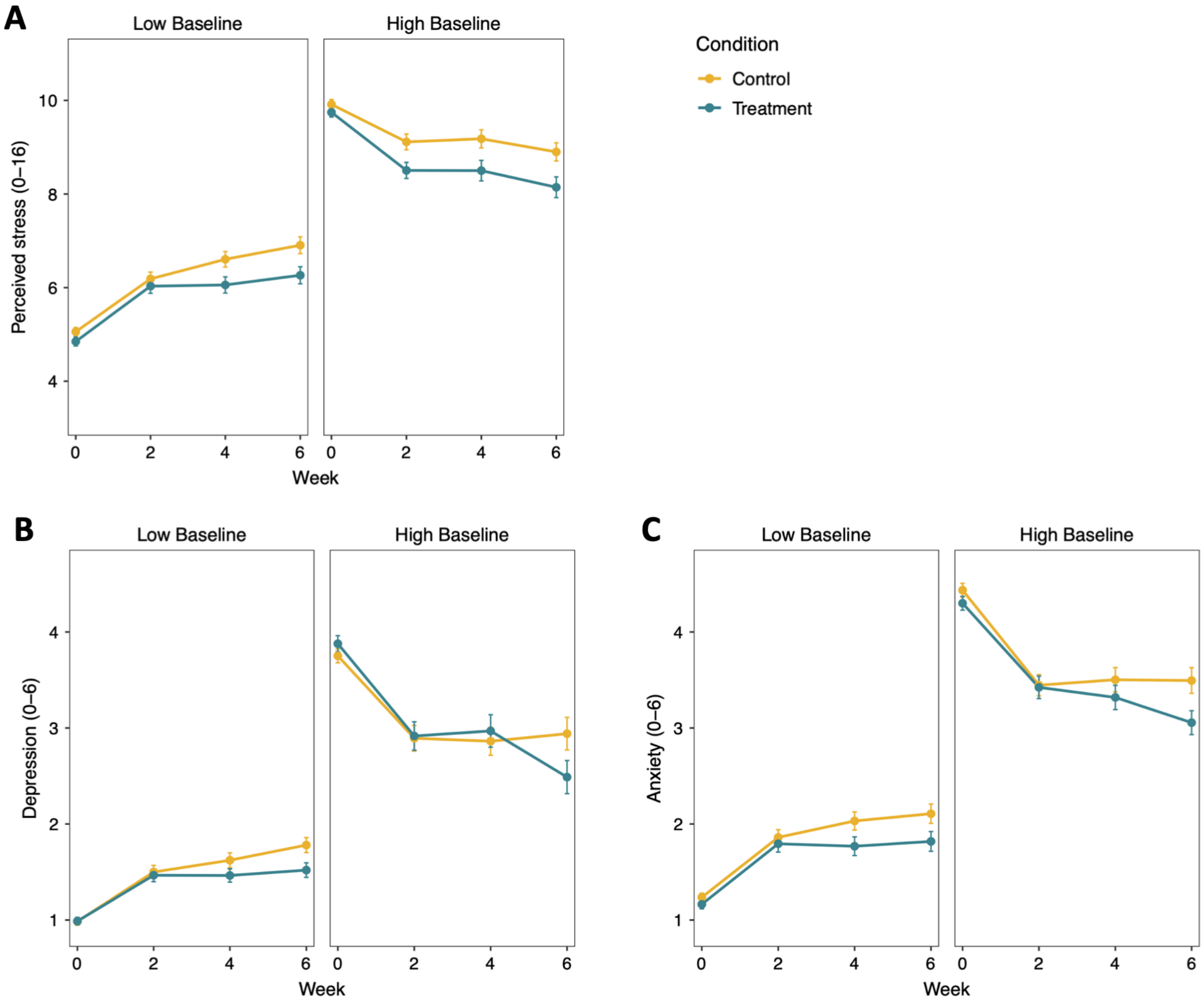

*Note.* Error bars indicate standard errors of the mean. Panel A shows perceived-stress trajectories for participants with lower (PSS-4 $< 8$) and higher (PSS-4 $\geq 8$) baseline stress. Panel B shows depression trajectories by baseline depressive-symptom severity (PHQ-2 $< 3$ vs $\geq 3$). Panel C shows anxiety trajectories by baseline anxiety-symptom severity (GAD-2 $< 3$ vs $\geq 3$).

**Table 2** Mixed-effects model estimates for perceived stress, depressive symptoms, and anxiety symptoms by baseline severity group

| Outcome | Baseline severity | Effect | $b$ | $SE$ | $t$ | $p$ value | Standardized effect [95% CI] |
|---|---|---|---|---|---|---|---|
| Perceived stress | Lower | Condition × Time | -0.08 | 0.04 | -2.24 | .025 | $\beta$ = -0.04 [-0.07, -0.005] |
| | | Time (control) | 0.61 | 0.05 | 11.99 | < .001 | $\beta$ = 0.27 [0.22, 0.31] |
| | | Time (treatment) | 0.44 | 0.05 | 8.26 | < .001 | $\beta$ = 0.20 [0.15, 0.24] |
| | | Treatment vs control (Week 6) | -0.33 | 0.13 | -2.59 | .010 | $d$ = 0.23 [0.05, 0.40] |
| | Higher | Condition × Time | -0.08 | 0.04 | -1.71 | .087 | $\beta$ = -0.03 [-0.07, 0.005] |
| | | Time (control) | -0.33 | 0.06 | -5.41 | < .001 | $\beta$ = -0.15 [-0.21, -0.10] |
| | | Time (treatment) | -0.48 | 0.06 | -7.46 | < .001 | $\beta$ = -0.21 [-0.26 to -0.15] |
| | | Treatment vs control (Week 6) | -0.38 | 0.15 | -2.56 | .011 | $d$ = 0.27 [0.06, 0.48] |
| Depressive symptoms | Low | Condition × Time | -0.05 | 0.02 | -2.83 | .005 | $\beta$ = -0.04 [-0.07, -0.01] |
| | | Time (control) | 0.26 | 0.02 | 10.91 | < .001 | $\beta$ = 0.22 [0.18, 0.26] |
| | | Time (treatment) | 0.17 | 0.02 | 7.56 | < .001 | $\beta$ = 0.15 [0.11, 0.19] |
| | | Treatment vs control (Week 6) | -0.13 | 0.05 | -2.40 | .017 | $d$ = 0.19 [0.03, 0.34] |
| | Elevated | Condition × Time | -0.08 | 0.04 | -2.08 | .037 | $\beta$ = -0.06 [-0.11, -0.003] |
| | | Time (control) | -0.27 | 0.05 | -5.38 | < .001 | $\beta$ = -0.21 [-0.28, -0.13] |
| | | Time (treatment) | -0.43 | 0.05 | -7.81 | < .001 | $\beta$ = -0.31 [-0.39, -0.23] |
| | | Treatment vs control (Week 6) | -0.24 | 0.12 | -1.94 | .054 | $d$ = 0.27 [-0.02, 0.56] |
| Anxiety symptoms | Low | Condition × Time | -0.05 | 0.02 | -2.18 | .030 | $\beta$ = -0.04 [-0.07, -0.004] |
| | | Time (control) | 0.29 | 0.03 | 10.31 | < .001 | $\beta$ = 0.23 [0.18, 0.27] |
| | | Time (treatment) | 0.20 | 0.03 | 6.34 | < .001 | $\beta$ = 0.16 [0.11, 0.21] |
| | | Treatment vs control (Week 6) | -0.14 | 0.07 | -2.00 | .046 | $d$ = 0.18 [0.004, 0.36] |
| | Elevated | Condition × Time | -0.05 | 0.03 | -1.88 | .060 | $\beta$ = -0.04 [-0.08, 0.002] |
| | | Time (control) | -0.30 | 0.04 | -7.17 | < .001 | $\beta$ = -0.20 [-0.26, -0.15] |
| | | Time (treatment) | -0.40 | 0.04 | -10.22 | < .001 | $\beta$ = -0.28 [-0.33, -0.22] |
| | | Treatment vs control (Week 6) | -0.22 | 0.09 | -2.47 | .014 | $d$ = 0.25 [0.05, 0.46] |

*Note.* $b$ indicates the unstandardized regression coefficient; *SE*, standard error; $\beta$, standardized coefficient; and $d$, standardized between-condition effect size. For condition × time interactions and time slopes, standardized effects are reported as $\beta$. For Week 6 treatment vs control contrasts, standardized effects are reported as $d$. All CIs are 95%.

**Perceived Stress.** Among participants with lower baseline stress (PSS-4 < 8), the condition × time interaction was significant ($p = .025$; Table 2): perceived stress increased in both conditions, but less in treatment ($d = -0.62$; 95% CI [-0.77, -0.46]) than control ($d = -0.79$; 95% CI [-0.95, -0.64]). At Week 6, perceived stress was lower in treatment than control ($d = 0.23$; 95% CI [0.05, 0.40]; $p = .010$). Among participants with higher baseline stress (PSS-4 ≥ 8), the condition × time interaction did not reach significance ($p = .087$): perceived stress decreased in both conditions, numerically more in treatment ($d = 0.64$; 95% CI [0.45, 0.83]) than control ($d = 0.48$; 95% CI [0.30, 0.67]). At Week 6, perceived stress was lower in treatment than control ($d = 0.27$; 95% CI [0.06, 0.48]; $p = .011$).

**Depressive Symptoms.** Among participants with low baseline depressive symptoms (PHQ-2 < 3), the condition × time interaction was significant ($p = .005$; Table 2): depressive symptoms increased in both conditions, but less in treatment ($d = -0.47$; 95% CI [-0.59, -0.34]) than control ($d = -0.69$; 95% CI [-0.82, -0.56]). At Week 6, depressive symptoms were lower in treatment than control ($d = 0.19$; 95% CI [0.03, 0.34]; $p = .017$). Among participants with elevated baseline depressive symptoms (PHQ-2 ≥ 3), the condition × time interaction was also significant ($p = .037$): depressive symptoms decreased in both conditions, with a larger decrease in treatment ($d = 1.03$; 95% CI [0.76, 1.31]) than control ($d = 0.56$; 95% CI [0.30, 0.82]). At Week 6, depressive symptoms were numerically lower in treatment than control, although the difference did not reach statistical significance ($d = 0.27$; 95% CI [-0.02, 0.56]; $p = .054$).

**Anxiety Symptoms.** Among participants with low baseline anxiety symptoms (GAD-2 < 3), the condition × time interaction was significant ($p = .030$; Table 2): anxiety symptoms increased in both conditions, but less in treatment ($d = -0.51$; 95% CI [-0.67, -0.35]) than control ($d = -0.68$; 95% CI [-0.82, -0.53]). At Week 6, anxiety symptoms were lower in treatment than control ($d = 0.18$; 95% CI [0.004, 0.36]; $p = .046$). Among participants with elevated baseline anxiety symptoms (GAD-2 ≥ 3), the condition × time interaction did not reach significance ($p = .060$): anxiety symptoms decreased in both conditions, with a numerically greater decrease in treatment ($d = 0.91$; 95% CI [0.73, 1.08]) than control ($d = 0.60$; 95% CI [0.42, 0.79]). At Week 6, anxiety symptoms were lower in treatment than control ($d = 0.25$; 95% CI [0.05, 0.46]; $p = .014$).

Across outcomes, the descriptive pattern was therefore one of less deterioration among participants with lower baseline severity and greater improvement among participants with higher baseline severity. Because baseline severity did not significantly moderate intervention effects, these patterns should not be interpreted as evidence that treatment effects differed statistically between severity groups.

## Meaningful Improvement Among Participants with Elevated Baseline Depressive and Anxiety Symptoms

We separately examined meaningful improvement in depressive symptoms among participants with elevated PHQ-2 scores ($\geq 3$) and in anxiety symptoms among those with elevated GAD-2 scores ($\geq 3$). Meaningful improvement was more common in the treatment than control condition for both depressive symptoms (46/88 [52.3%] vs 32/101 [31.7%]; RR = 1.65; 95% CI [1.16, 2.34]; $p = .004$; NNT = 4.9; 95% CI [2.9, 14.8]) and anxiety symptoms (91/180 [50.6%] vs 67/176 [38.1%]; RR = 1.33; 95% CI [1.05, 1.68]; $p = .02$; NNT = 8.0; 95% CI [4.4, 44.5]). Conservative sensitivity analyses classifying participants with missing Week 6 data as nonresponders yielded the same pattern (depressive symptoms: RR = 1.79; 95% CI [1.22, 2.62]; anxiety symptoms: RR = 1.33; 95% CI [1.03, 1.73]; Supplementary Note 6).

## Stress Pathway Analyses

The stationary RI-CLPM fit the data well (robust CFI = .995; robust RMSEA = .029; SRMR = .026) and did not fit significantly worse than the unconstrained model (scaled $\Delta\chi^2(18) = 20.15$; $p = .324$), supporting time-invariant lagged paths (Fig. 4; full fit statistics in Supplementary Note 7). Stable between-person levels of perceived stress, depressive symptoms, and anxiety symptoms were strongly correlated ($r$ = .69–.78). At the within-person level, elevations in perceived stress predicted higher depressive symptoms 2 weeks later ($b = 0.066$; 95% CI [0.029, 0.104]; $p < .001$; standardized $\beta$ = .12–.13 across intervals) and higher anxiety symptoms ($b = 0.044$; 95% CI [0.004, 0.083]; $p = .031$; $\beta$ = .07–.08). Reverse pathways from depressive symptoms to subsequent perceived stress ($p = .073$) and anxiety symptoms to subsequent perceived stress ($p = .279$) did not reach statistical significance.

Treatment was associated with lower within-person perceived stress at Week 4 ($b$ = -0.414; 95% CI [-0.728, -0.101]; $p$ = .010) and Week 6 ($b$ = -0.467; 95% CI [-0.791, -0.143]; $p$ = .005), but not at Week 2 ($p$ = .150).

**Fig. 4:** Random-intercept cross-lagged panel model of perceived stress, depressive symptoms, and anxiety symptoms.

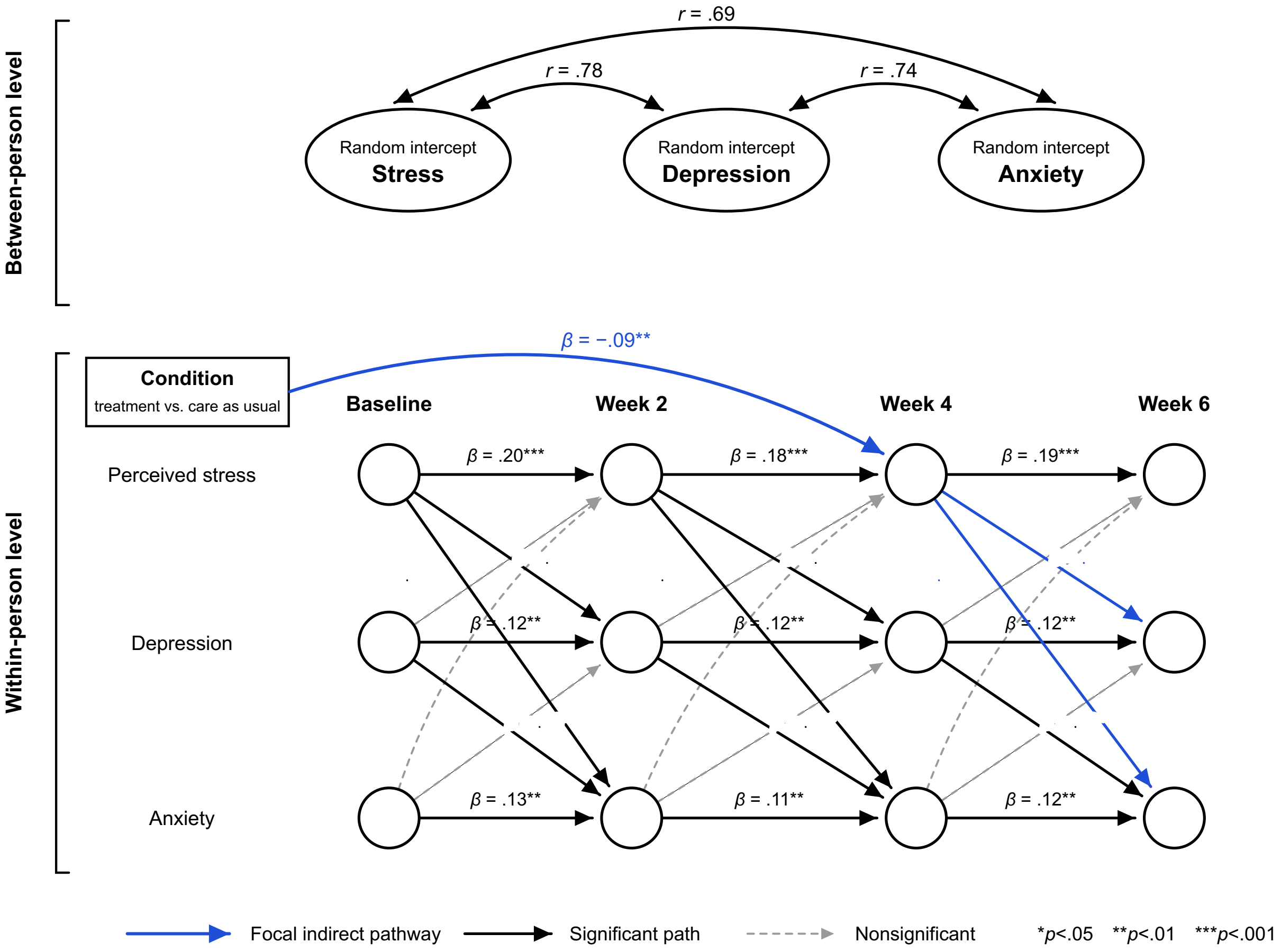

*Note.* Ovals represent stable between-person random intercepts, and circles represent occasion-specific within-person deviations. Standardized coefficients ($\beta$) are shown. Corresponding unstandardized autoregressive and cross-lagged paths were constrained to equality across the three 2-week intervals; standardized coefficients vary slightly across intervals because of wave-specific variances. Blue arrows highlight the focal pathway from treatment to Week 4 perceived stress and from Week 4 perceived stress to Week 6 depressive and anxiety symptoms. Solid black arrows indicate statistically significant paths and dashed gray arrows indicate nonsignificant paths. *$p$ < .05; **$p$ < .01; ***$p$ < .001.

All 5,000 bootstrap resamples converged and yielded admissible solutions. The focal indirect effects were consistent with an indirect pathway from treatment through lower perceived stress at Week 4 to lower depressive symptoms at Week 6 (indirect effect = -0.027; 95% percentile bootstrap CI [-0.056, -0.004]) and lower anxiety symptoms at Week 6 (-0.018; 95% CI [-0.044, -0.0003]). Earlier Week 2 and serial stress pathways had confidence intervals that included zero (Supplementary Note 7). Across two sensitivity analyses, the focal indirect effects remained negative; confidence intervals excluded zero in the conventional CLPM and narrowly included zero when treatment was additionally allowed to predict the RI-CLPM random intercepts (Supplementary Note 7).

## Discussion

To our knowledge, this is the first randomized trial in an unscreened general population testing a purpose-built generative AI platform as first-line support spanning prevention and early intervention for perceived stress, depression, and anxiety. Participants assigned to use Flourish twice weekly showed more favorable trajectories across all three outcomes than those assigned to care as usual, with lower perceived stress, depressive symptoms, and anxiety symptoms by Week 6. Benefits were observed across baseline severity: among participants with low baseline severity, Flourish reduced deterioration relative to control, consistent with a broader preventive effect; among those with elevated severity, Flourish produced greater improvement, consistent with an early intervention effect. Among participants with elevated depressive and anxiety symptoms, Flourish also increased rates of meaningful symptom improvement for depressive symptoms (RR = 1.65) and anxiety symptoms (RR = 1.33). These findings extend prior work showing that app- and chatbot-based interventions can reduce symptoms of depression and anxiety.[27,29,30]

The trial also points to perceived stress as a potential pathway to broader symptom improvement. Perceived stress—the extent to which demands feel unpredictable, uncontrollable, and overwhelming[48]—is implicated in depression, anxiety, and other internalizing psychopathology[61] and predicts later mental disorder in young people.[6] Treatment was associated with within-person reductions in perceived stress by Week 4, whereas effects on depressive and anxiety symptoms emerged at Week 6; lower stress in turn predicted fewer subsequent symptoms. Flourish combines emotional awareness, conversational coping support, structured skills, and action planning, which may help users experience demands as more manageable and reduce progression from stress to broader symptoms.

The overall pattern is consistent with a broadly deployable first-line support model combining scalable, self-guided access with clinician oversight. For individuals with lower baseline severity, such support may help prevent deterioration during demanding periods and during a developmental window when many psychiatric conditions first emerge.[62] For those already experiencing elevated distress, greater symptom reductions and higher rates of meaningful improvement suggest potential value as an early intervention resource. This dual benefit aligns with the dynamic nature of psychological distress, which fluctuates along a continuum and may benefit from support spanning stress management, prevention, and early intervention.

The present findings also differ from an earlier preregistered randomized trial of Flourish[41], which improved well-being-related outcomes but did not significantly reduce perceived stress, depressive symptoms, or anxiety symptoms. The current trial evaluated an expanded platform with a more advanced AI architecture designed to provide more personalized and targeted support for psychological distress and found significant effects across all three outcomes. Although the contributions of individual platform features remain to be tested, the contrasting findings suggest that AI mental health platforms may benefit from integrating multiple evidence-based strategies rather than relying on a single intervention framework.

Several limitations warrant consideration. First, the care-as-usual control condition limits conclusions about whether effects were attributable to Flourish-specific features rather than nonspecific factors such as attention or expectation. Second, depression and anxiety were assessed using the PHQ-2 and GAD-2, which are well-validated screening measures but not diagnostic instruments, limiting inferences about effects on formally diagnosed disorders. Third, this trial focused on young adults and included a predominantly female sample. Although this population is particularly relevant given the elevated burden of depression and anxiety in young adulthood,[63] especially among women,[64,65] the sample composition may limit generalizability to other populations. Fourth, the 6-week duration limits conclusions about durability. Fifth, the mixed-effects analyses and RI-CLPM estimation using FIML assumed that data were missing at random; although attrition was similar across conditions, this assumption cannot be verified. Sixth, concurrent psychotherapy and medication use were not recorded, limiting characterization of the care context and comparison of standalone versus adjunctive use. Finally, the stress pathway analyses were post hoc. Although random-intercept decomposition estimates within-person indirect effects net of stable between-person differences, it cannot exclude time-varying confounding of the stress-symptom association (e.g., sleep or behavioral activation); use of brief observed composites and conceptual overlap among stress, depression, and anxiety may also complicate interpretation of cross-lagged associations. These analyses support perceived stress as a potential mechanism but do not establish a causal stress-symptom pathway.

Future research should examine the durability and generalizability of symptom improvements and identify which interventions work best for whom and when, including through just-in-time adaptive interventions (JITAIs). Future studies should also causally test the stress-symptom pathway, using approaches such as denser longitudinal assessments and experimental manipulation of stress-focused components. At the health-system level, beyond standalone self-guided use, purpose-built AI should be evaluated within stepped-care, blended-care, and therapy-companion models,[66] including whether benefits persist or increase when AI complements ongoing treatment and how such systems can flexibly support individuals before, during, and after clinical care.

Together, these findings provide randomized evidence that a purpose-built, clinician-overseen AI platform can improve trajectories of perceived stress, depressive symptoms, and anxiety symptoms in an unscreened population, across levels of baseline severity. They also point to perceived stress as a potential pathway to broader benefits. By combining the evidence base and structure of self-guided digital interventions with the flexibility and engagement of conversational AI, such platforms may offer scalable first-line support spanning prevention and early intervention.

## Data Sharing Statement

Deidentified participant data, a data dictionary, analytic code, the trial protocol, and the statistical analysis plan are available on the Open Science Framework (https://osf.io/w8z6n/overview?view_only=67aea8e7ce31494989766062753988b5), and will remain available indefinitely to anyone who wishes to access them, for any purpose, without requiring investigator support or a signed data access agreement.

## Funding

This study received no external funding. Flourish Science provided access to the intervention.

## Author Contributions

Study concept and design: Cachia, Zhao, Pu, Liao. Data management: Pu, Liao. Analysis and interpretation of data: Liao, Cachia, Zhao, Fortgang. Drafting of the manuscript: Cachia, Zhao. Critical revision of manuscript for important intellectual content: Pu, Liao, Keijsers, De Freitas, Fortgang. Study supervision: Pu, Liao.

## Conflict of Interest Disclosures

J.Y.A.C. and X.Z. are employees of and serve on the board of directors of Flourish Science, a public benefit corporation that developed the Flourish app. J.D.F. is an advisor for Flourish Science and holds shares in the company. R.G.F. joined Flourish Science as a compensated advisor providing clinical guidance on the platform and its safety-related features after the study was completed and received no compensation from the company during the study period. All other authors declare no conflicts of interest. No authors received compensation for administering the study or for work on this manuscript.